\documentclass[letterpaper]{article}
\usepackage[draft]{aaai2027} 
\usepackage[hyphens]{url} 
\usepackage{graphicx} 
\usepackage{natbib} 
\usepackage{caption} 
\usepackage{booktabs}
\usepackage{amsmath}
\usepackage{amssymb}
\usepackage{array}
\usepackage{multirow}
\usepackage{tabularx}
\usepackage{makecell}

\newcommand{\dataset}{\textbf{MIMIC-XQ}}
\newcommand{\system}{\textbf{Cost-Efficient Hybrid Execution-in-the-loop Text-to-Query Framework (CHIEF)}}

\title{CHIEF: Cost-Efficient Hybrid Text-to-Query Execution-in-the-loop Framework over EHR Tables and Clinical Notes}
\author{Wenlong Zhang\textsuperscript{1}, Denghui Zhang\textsuperscript{1}, Lixian Chen\textsuperscript{2},\\
Efe Ozkaya\textsuperscript{3}, Tian Shi\textsuperscript{4}, Ping Wang\textsuperscript{1}}
\affiliations{\textsuperscript{1}Stevens Institute of Technology\\
\textsuperscript{2}University of Delaware, Newark, USA (\texttt{chenllxc@udel.edu})\\
\textsuperscript{3}Icahn School of Medicine at Mount Sinai\\
\textsuperscript{4}Exciton Research}

\begin{document}
\maketitle
\pagestyle{plain}\thispagestyle{plain}

\begin{abstract}
Clinical questions often require evidence from structured tables and unstructured notes, yet existing natural-language interfaces usually treat SQL generation and text retrieval as separate tasks. We study query authoring, in which a large language model (LLM) authors executable queries while database services perform retrieval, filtering, joins, and aggregation. We introduce \dataset{}, a six-route benchmark containing $7{,}883$ questions over MIMIC-IV and MIMIC-IV-Note, with executable gold programs and verified answers. We present \system{}, a router-assisted, execution-in-the-loop agent that integrates PostgreSQL, Elasticsearch, and a local join service. On an aligned 100-question evaluation, CHIEF answers all 48 count questions exactly, compared with 12 for BlendSQL; on 52 row-set questions, its macro precision, recall, and F1 are $0.987$, $0.197$, and $0.305$, compared with $0.486$, $0.017$, and $0.032$ for BlendSQL. CHIEF uses $75\times$ fewer LLM tokens than BlendSQL. On $5{,}004$ scalar questions from the $5{,}505$-instance Text-to-Query collection, CHIEF achieves $0.984$ execution accuracy, compared with $0.954$ for single-query generation. On $1{,}778$ compositional questions, CHIEF reaches $0.781$ accuracy, compared with $0.675$ for program one-shot and $0.575$ for single-query generation. Ablations show that the main gain comes from multi-step execution with backend feedback, whereas explicit operator hints have only a small effect. These results support execution-in-the-loop query authoring for accurate scalar cross-store questions and LLM-token efficiency, while complete row-set recovery remains challenging.

\end{abstract}

\section{Introduction}

\begin{figure}[!tp]
    \centering
    \includegraphics[width=\columnwidth]
    {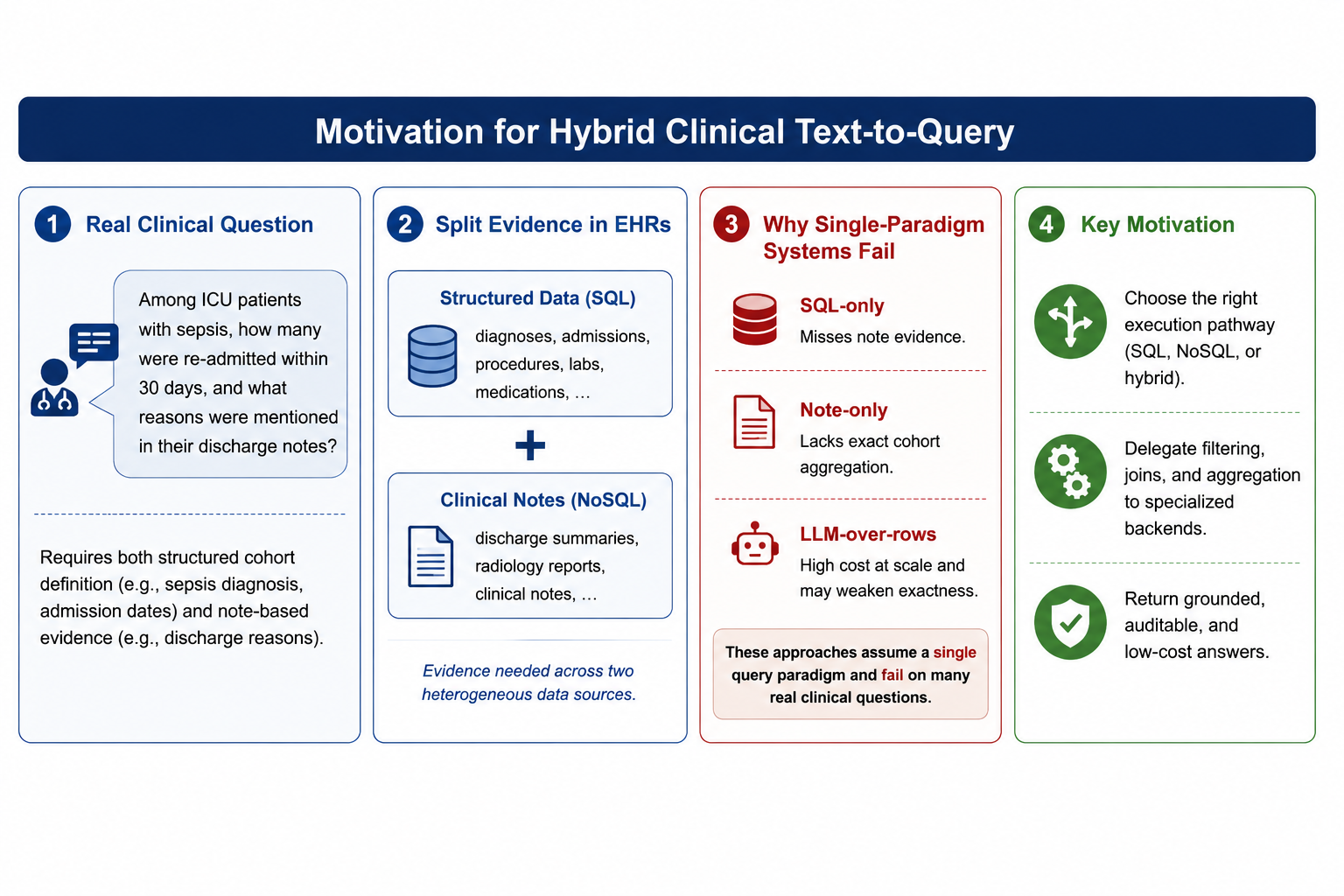}
    \caption{Motivation for hybrid clinical Text-to-Query.}
    \label{fig:motivation}
\end{figure}

Natural-language interfaces can make electronic health records (EHR) accessible without requiring every user to write database code. Executable interfaces are particularly useful for cohort analysis because their answers can be traced to a database snapshot and rerun after a schema or cohort definition changes. Most work, however, treats accessing structured records and clinical text as separate tasks. Text-to-SQL maps questions to relational queries, while note-centered systems retrieve passages and generate answers from text.
MIMIC-IV reflects this separation: structured clinical events and deidentified notes are released as linked but distinct resources
\citep{johnson2023mimiciv,PhysioNet-mimic-iv-note-2.2}.

Many practical questions cross that boundary. A diagnosis table may define an admission cohort, while a discharge summary supplies the requested medical terms;
conversely, a note search may identify admissions that must be aggregated by insurance or outcome in a relational table. Other questions may also require the union
or intersection of two different type infromation. Figure~\ref{fig:motivation} shows an example question that requires a specific execution order: first identifying a
patient- or admission-level linking key, and then applying explicit counting semantics. They cannot be covered by structured EHR Text-to-SQL alone \citep{lee-etal-2022-ehrsql}, and they differ from answer-extraction tasks over mixed EHR evidence \citep{bardhan-etal-2022-drugehrqa}.

Hybrid query systems offer useful abstractions. SUQL adds free-text operators to SQL \citep{liu2024suql}; BlendSQL inserts language-model operations into
relational programs \citep{glenn2024blendsql}; and HybGRAG retrieves from linked textual and relational representations \citep{lee2025hybgrag}. However, in
systems that invoke a language model on surviving rows or passages, model use can grow with the candidate set. Exact admission counts also depend on how
row-level judgments, duplicates, and missing links are handled.

To address these gaps, we first formulate hybrid clinical Text-to-Query as
an execution-planning problem over structured records and clinical notes.
The resulting \dataset{} benchmark covers six execution routes, ranging
from single-store SQL or note search to directed and parallel cross-store
plans. Each question is paired with an executable reference program and a
database-produced answer, allowing systems to be evaluated on the result
of execution rather than on surface-level query similarity.

We then design \system{}, which combines a compact biomedical router with
an LLM query-authoring agent. The router provides a confidence-aware route
prior, while shared alias expansion and ICD-title resolution normalize
clinical concepts before planning. The agent can invoke three read-only
interfaces: PostgreSQL for cohort construction, temporal filtering, and
aggregation; Elasticsearch for note-mention search and distinct-admission
counting; and a local hybrid service for admission-level joins and set
operations across the two backends. After each call, the model receives
only a scalar, a bounded row sample, or a structured error, and may revise
the query or request another operand. Query and result checks are included
in the execution loop, with an optional final retry for malformed or
ungrounded answers. Large note collections and identifier sets remain in
the database services, making intermediate execution observable without
placing corpus-scale records in the LLM context.
Overall, we make three contributions:
\begin{itemize}
    \item We formulate hybrid clinical Text-to-Query as six execution routes
    and introduce the \dataset{} benchmark, with 600 curated route questions, 5,505
    Text-to-Query instances, and 1,778 hard compositional questions.

    \item We implement \system{}, a compact execution-in-the-loop query-authoring agent with read-only SQL, note-search, and hybrid-intersection tools. The system
    keeps large retrieved sets out of the model context.

    \item We compare query authoring with an adapted LLM-over-rows baseline, single-query generation, and a one-shot multi-call program. Evaluation separates scalar accuracy, row-set quality, execution, and token use.
\end{itemize}

\section{Related Work}
\paragraph{Clinical Text-to-Query and EHR question answering.}  MIMICSQL provides a Text-to-SQL benchmark over MIMIC-III, with question templates support Question-to-SQL generation task
\citep{wang2020text}. SM3 broadens medical Text-to-Query to SQL, MQL, Cypher, and SPARQL over synthetic Synthea records
\citep{sivasubramaniam2024sm3}. These benchmarks cover multiple structured
schemas and query languages, but not joint execution over relational records
and a separate clinical-note index.

Other resources focus on notes or mixed EHR evidence. DrugEHRQA contains medication questions grounded in MIMIC-III discharge summaries, with a baseline that selects a table or note QA component
\citep{bardhan-etal-2022-drugehrqa}. EHRNoteQA evaluates open-ended and multiple-choice questions over discharge summaries \citep{kweon-etal-2024-ehrnoteqa}. EmrQA is a large-scale clinical question-answering corpus \cite{pampari-etal-2018-emrqa}. A recent survey organizes EHR QA by data modality, task, and evaluation method \citep{bardhan-etal-2024-ehrqasurvey}.
\dataset{} instead makes a cross-store executable program the prediction target and scores its database result.

\paragraph{Hybrid structured and textual access.}
HybridQA and OTT-QA require evidence from tables and linked passages; OTT-QA
also requires retrieval from a large corpus
\citep{chen-etal-2020-hybridqa,chen2021ottqa}. SUQL extends SQL with
\texttt{ANSWER} and \texttt{SUMMARY} operators over free text and compiles
queries to apply relational filters before expensive text operations
\citep{liu2024suql}. BlendSQL combines native SQL with LLM-based map, QA, and
join ingredients \citep{glenn2024blendsql}. HybGRAG retrieves from textual
and relational knowledge bases and uses a critic to refine retrieval
\citep{lee2025hybgrag}. These systems establish the value of explicit hybrid
structure. Our focus is narrower: exact operations over admission-linked EHR
tables and notes, with the language model authoring queries rather than
classifying each note row.

\paragraph{Execution-guided generation.}
DART-SQL uses database content and execution results to refine generated SQL
\citep{mao-etal-2024-enhancing}. EHRAgent executes code over multi-table EHRs
and revises its plan after errors \citep{shi-etal-2024-ehragent}. These
methods motivate execution-in-the-loop but operate over relational data.
\system{} studies the same idea when evidence is split between PostgreSQL and
Elasticsearch and linked by patient or admission identifiers. We additionally
compare interactive execution with a one-shot generator that can emit an
entire multi-call program, isolating feedback from program expressiveness.

\section{\dataset{} Benchmark}
\label{sec:benchmark}

\dataset{} evaluates whether a system can author an executable plan over
structured EHR tables, indexed notes, or both. An instance is
$x=(q,z,\pi^\star,y^\star,t,u)$, where $q$ is the question, $z$ the route,
$\pi^\star$ a reference SQL query or typed plan, $y^\star$ its executed
answer, $t$ the answer type, and $u$ the answer unit (patient, admission,
note, or scalar). We score executed answers rather than program strings
because different queries can produce the same result.

\subsection{Data and Task Scope}

We use MIMIC-IV v3.1 and MIMIC-IV-Note v2.2
\citep{johnson2023mimiciv,PhysioNet-mimiciv-3.1,
PhysioNet-mimic-iv-note-2.2}. PostgreSQL stores admissions, diagnoses, the
ICD dictionary, and prescriptions; Elasticsearch stores discharge summaries
and radiology reports. Table~\ref{tab:dbstats} describes the fixed local
snapshots. Every indexed note has \texttt{subject\_id}; 1,476,551 notes
(55.7\%) also have \texttt{hadm\_id}. Admission-level cross-store questions
use only records linked by \texttt{hadm\_id}.

\begin{table}[t]
\centering
\caption{Fixed backend snapshots. ``Linked'' denotes records with the stated
coverage, not unique rows in another table.}
\label{tab:dbstats}
\footnotesize
\setlength{\tabcolsep}{3.2pt}
\renewcommand{\arraystretch}{1.05}
\begin{tabular}{@{}lrr@{}}
\toprule
Resource & Records & Coverage / size \\
\midrule
\multicolumn{3}{@{}l}{\textit{PostgreSQL: MIMIC-IV v3.1}}\\
\texttt{admissions} & 546,028 & 223,452 patients\\
\texttt{diagnoses\_icd} & 6,364,488 & 545,497 admissions\\
\texttt{d\_icd\_diagnoses} & 112,107 & 111,594 entries\\
\texttt{prescriptions} & 20,292,611 & admission--drug rows\\
\midrule
\multicolumn{3}{@{}l}{\textit{Elasticsearch: MIMIC-IV-Note v2.2}}\\
\texttt{discharge} & 331,793 & 3.28 GB\\
\texttt{radiology} & 2,321,355 & 2.51 GB\\
\textbf{All notes} & \textbf{2,653,148} & \textbf{5.79 GB}\\
\bottomrule
\end{tabular}
\end{table}

\begin{table}[t]
\centering
\caption{Benchmark collections. Main experiments score different output
subsets as specified in the Experiments section.}
\label{tab:collections}
\footnotesize
\setlength{\tabcolsep}{4pt}
\begin{tabular}{@{}lrrl@{}}
\toprule
Collection & $n$ & Families & Outputs\\
\midrule
Curated route & 600 & 6 routes & count, set\\
Text-to-query & 5,505 & 6 routes & count, set\\
Hard compositional & 1,778 & 6 families & int, float, str\\
\midrule
\textbf{Total} & \textbf{7,883} & &\\
\bottomrule
\end{tabular}
\end{table}

The route taxonomy describes the dependency:
Structured-Only, Note-Only,
Structured$\rightarrow$Note,
Note$\rightarrow$Structured, Parallel-Fusion, and
\textit{Temporal-Aggregation}. The first two use one store. The two directed routes use one store to constrain the other. Parallel-Fusion combines
independently defined sets. Temporal-Aggregation covers relational time, grouping, and within-patient temporal relations.

\subsection{Problem formulation}
Let $D_s$ denote structured EHR tables and $D_n$ indexed clinical notes. Given a question $q$, a hybrid system must produce an answer $y$ and execution evidence $E$. We represent an executable plan as
\begin{equation}
\pi=(z,o_s,o_n,\ell,\tau,a),
\end{equation}
where $z$ is the route type, $o_s$ and $o_n$ are structured and note operators, $\ell$ is the linking key (e.g., \texttt{hadm\_id}), $\tau$ is an optional temporal condition, and $a$ is an aggregation or set operator. Execution is delegated to the databases: $E=\operatorname{Exec}(\pi,D_s,D_n)$ and $y=\operatorname{Render}(q,E)$. For an LLM-over-rows method that evaluates $m$ candidate records, model-side work grows with the serialized candidates, approximately $\Theta(\sum_{i=1}^{m}|r_i|)$. In our design the LLM consumes only the question, schema/tool descriptions, and compact execution results; corpus-dependent scanning stays in indexed backends. This does not make database execution constant-time, but it decouples LLM token use from the number and length of candidate notes.

\paragraph{Instance schema.}
Each instance is a JSON object with fields \texttt{qid}, \texttt{split}, \texttt{category}, \texttt{family\_id}, \texttt{question}, \texttt{answer\_format}, \texttt{entities}, \texttt{gold\_query} (SQL, ES, or a typed hybrid plan), \texttt{gold\_execution\_path}, \texttt{gold\_answer}, \texttt{evidence}, and \texttt{metadata}. Storing the database-returned \texttt{gold\_answer} separately from a natural-language summary enables evaluation at both the tool-execution level and the final-answer level.

\paragraph{Program-First Construction.}

Construction begins with a route, entities, and operators. A deterministic reference program is executed over the fixed backends, and its typed result is stored. A natural-language question is then generated from the program. Gold answers therefore come from database execution. For the curated set, we profile 15 most frequence note concepts and 60 frequent diagnosis codes. Of the $60\times15=900$ diagnosis-concept combinations, 885 have at least 30 linked admissions and 30 matched notes. This support threshold avoids
unstable tiny cohorts but overrepresents common conditions. The larger Text-to-Query set uses 101 indexed note terms. An alias lexicon maps note concepts to surface forms; diagnosis mentions are resolved through \texttt{d\_icd\_diagnoses}. Hard questions contain natural disease names, not the resolved ICD titles.

Table~\ref{tab:collections} summarizes the three collections; complete per-family counts appear in the supplement. The curated route set contains 600 questions (100 per route) and is split into 100 development and 500 test questions. The split uses random seed 42 and is stratified by route and answer
format. It is not entity- or template-disjoint. The 5,505-instance Text-to-Query set emphasizes route coverage and includes 5,004 scalar-count and 501 row-set instances. The 1,778 instance hard set covers multi-diagnosis AND/OR, absolute count differences and 30-day readmission, grouped argmax and means, exclusions, and note percentages.

\paragraph{Output and text semantics.}
Percentages are $100|C\cap N|/|C|$ and exclusions are
$|C|-|C\cap N|$. Note predicates use alias-expanded Elasticsearch
\texttt{match\_phrase}. They test literal mention occurrence, not assertion:
negation, uncertainty, and historical status are not resolved. Note,
admission, and patient counts deduplicate by \texttt{note\_id},
\texttt{hadm\_id}, and \texttt{subject\_id}, respectively.

All reference programs execute before inclusion and can be rerun through the canonical executor. To complement deterministic execution checks, we apply automated review to assess question clarity, route consistency, query--answer agreement, and semantic plausibility. Review flags support error discovery and engineering triage but are not treated as gold labels or substitutes for clinician validation. Two human reviewers examined all 66 questions that did not pass automated review. They agreed on 63; the three disagreements were resolved by joint adjudication. Because each disagreement concerned documented benchmark semantics rather than an execution or gold-answer defect, all 66 flagged questions were retained and none was replaced. The final curated set therefore contains 600 questions: 534 automated passes plus 66 human-reviewed flags. Full composition, examples, and quality boundaries appear in the supplement's Benchmark Construction and Task Semantics section.

\section{CHIEF Agent}
\label{sec:system}

\system{} assigns corpus access to database systems and plan authoring to an LLM. It is router-assisted but \emph{ungated at the tool layer}: a BioLinkBERT classifier provides an advisory route prior, while the planner can call SQL, note search, or the hybrid service at every model turn. The router neither selects nor hides tools.

\begin{figure*}[t]
\centering
\includegraphics[width=0.98\textwidth]{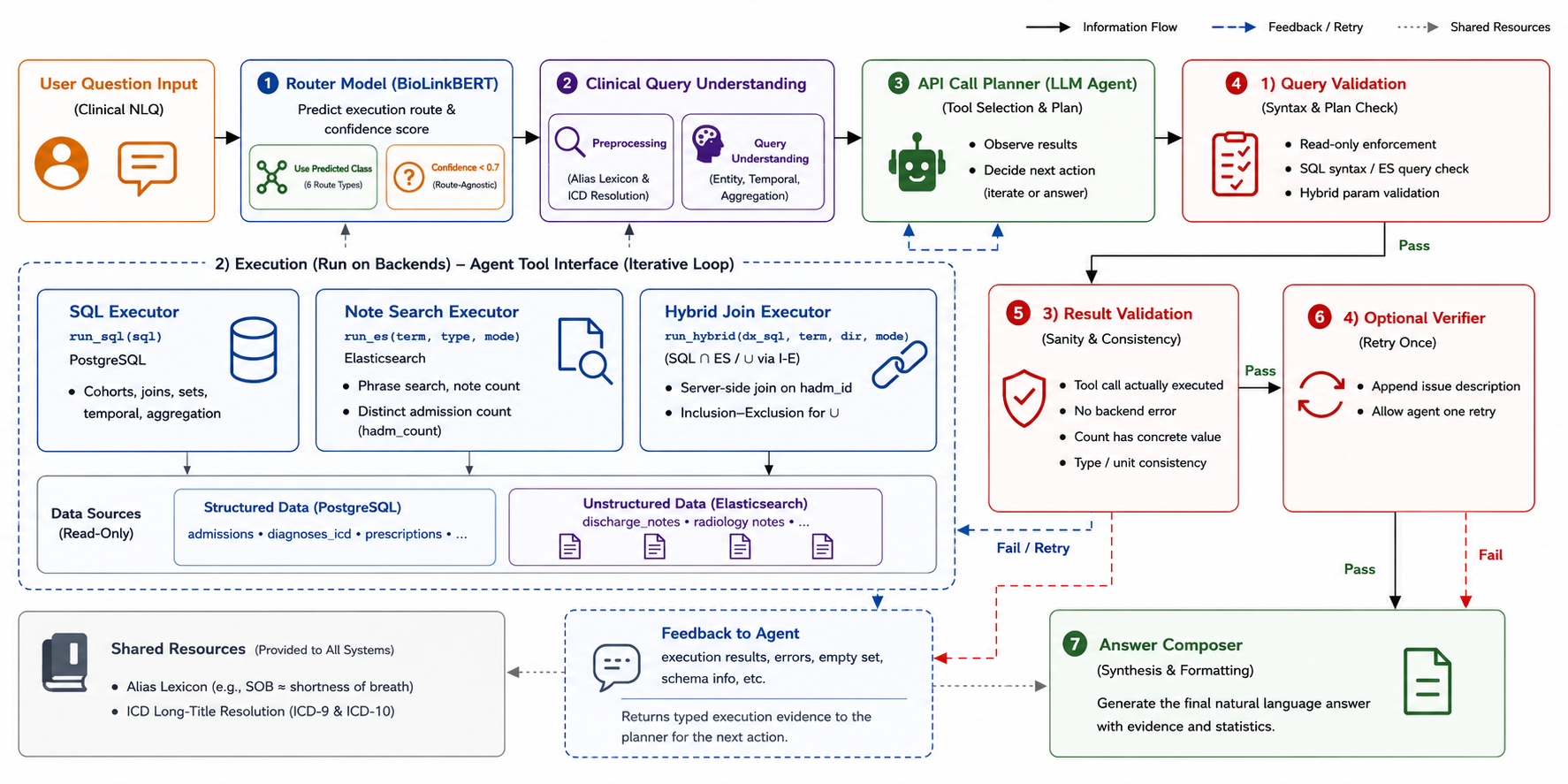}
\caption{Architecture of \system{}.}
\label{fig:architecture}
\end{figure*}

Figure~\ref{fig:architecture} presents the full framework. A BioLinkBERT
router first predicts an execution route and a confidence score. When the
confidence is at least $0.7$, the predicted route is provided to the agent
as a planning hint; otherwise, the agent operates without route guidance.
The route hint does not disable any tool, so the agent may select a
different execution path after observing backend results or errors. Shared
clinical preprocessing resolves note aliases and diagnosis names before an
LLM agent iteratively invokes one of three read-only interfaces. Each call
passes through query validation, backend execution, and result validation.
When validation fails, structured feedback is returned to the agent. An
optional verifier may permit one final retry before the validated result is
sent to the answer composer.

\subsection{Confidence-Aware Route Assistance}
The six-way router predicts SQL-Only, Note-Only, SQL-to-Note,
Note-to-SQL, Parallel-Fusion, or Temporal-Aggregation. In evaluation,
\texttt{ROUTER\_TYPE} is set to \texttt{model}, loading a fine-tuned
BioLinkBERT classifier. If its maximum probability is at least $\tau=0.7$, the predicted
route is passed to the planner as an initial prior. Otherwise no route is
asserted and the agent self-routes from the question and tool schemas. Even
above the threshold, the prior is non-binding: every query tool remains
available so the execution loop can recover from a mistaken route.

This design separates route recognition from execution correctness. We report the router's classification and confidence behavior as a standalone diagnostic below.

\subsection{Loop-in Execution}
Given a question and tool schemas, the model may issue one or more calls, observe their compact outputs, revise a failed query, request another operand, and finally emit a typed answer. This distinguishes the agent from
(i) a single-query generator, which authors one canonical backend query, and
(ii) a one-shot program generator, which emits a complete sequence before
observing execution. The default loop does not impose a fixed tool-round limit; the one-round ablation forces an answer after the first tool round.

The shared alias lexicon is enabled for the evaluation environment. Diagnosis resolution is not a separate neural preprocessing stage: model-authored SQL
joins \texttt{d\_icd\_diagnoses} and matches long titles.

\subsection{Implemented Tools}
\texttt{run\_sql(sql)} sends one PostgreSQL statement beginning with
\texttt{SELECT} to a local FastAPI service. A keyword guard rejects common write and schema-changing operations; it is not a security-complete SQL parser. Scalar aggregates are returned directly, while row responses are truncated at 200.
\texttt{run\_es(term,type,mode)} performs alias-expanded note search and can return a note count, distinct linked-admission count, or note rows. Row mode defaults to 50 results; this is a default, not a hard code-level cap.
\texttt{run\_hybrid(...)} executes the SQL
cohort and Elasticsearch search, collects their complete linked
\texttt{hadm\_id} sets in the local service process, and computes their exact intersection. Count mode returns the full scalar; row mode returns at most 30 admission or note rows. This is a service-process set operation, not a native
cross-database join or a materialized-handle interface.

\subsection{Lightweight Verifier}
The optional verifier checks only that a query tool was called, no tool error was returned, and a count answer contains a digit. On failure it appends the issue and permits one retry. It does not compare with gold, validate units, or perform clinical entailment. It fired on 0.4\% of the curated test run and did not change scalar accuracy, a negative result reported to avoid attributing the main gains to verification.

\begin{table*}[t]
\centering
\caption{Aligned comparison on the same 100-question subset. Row-set scores are macro-averaged. Runtime is runner wall-clock time, not controlled database compute. Hybrid indicates whether the system can combine structured tables and free-text notes. SUQL proceeded on only 0.06\% of inputs; therefore comparable
executed-answer metrics are unavailable.}
\label{tab:aligned}
\small
\setlength{\tabcolsep}{3.8pt}
\begin{tabular}{@{}llrrrrrrrr@{}}
\toprule
& & \multicolumn{2}{c}{Count ($n=48$)}
& \multicolumn{3}{c}{Row set ($n=52$)}
& \multicolumn{2}{c}{All 100}
& \multicolumn{1}{c}{Capability}\\
\cmidrule(lr){3-4}
\cmidrule(lr){5-7}
\cmidrule(lr){8-9}
\cmidrule(l){10-10}
System & Model
& Exact & Acc.
& Prec. & Recall & F1
& Tokens & Min.
& Hybrid\\
\midrule

CHIEF & GPT-5 mini
& \textbf{48/48} & \textbf{1.000}
& \textbf{0.987} & \textbf{0.197} & \textbf{0.305}
& 0.722M & 53.9
& Yes\\

One-Shot & GPT-5 mini
& 45/48 & 0.938
& 0.862 & 0.145 & 0.231
& 0.120M & 17.2
& No\\

BlendSQL & GPT-5 mini
& 12/48 & 0.250
& 0.486 & 0.017 & 0.032
& 54.392M & 43.5
& Yes\\

SUQL & GPT-5 mini
& -- & --
& -- & -- & --
& 0.975M & --
& Yes\\

\bottomrule
\end{tabular}
\end{table*}

\paragraph{Data boundary.}
The LLM receives schemas, prompts, bounded rows, scalar aggregates, and error
objects. Full note text and large identifier sets remain in the backends or
local service. This reduces model tokens; it does not imply constant database
runtime or lower infrastructure cost.

\section{Experiments}
\label{sec:experiments}

We evaluate CHIEF through three research questions.
\textbf{RQ1} asks whether query authoring provides more accurate and
LLM-efficient answers than an LLM-over-rows design.
\textbf{RQ2} asks whether access to intermediate execution results
improves compositional query answering beyond the ability to express a
multi-call program.
\textbf{RQ3} examines how the results vary across execution routes,
evaluation scales, generation models, and repeated runs. Detailed
statistical tests, failure categories, route-classification results, and
execution traces are provided in the supplement.

\subsection{Evaluation Protocol}

\paragraph{Evaluation sets.}
The aligned evaluation contains 100 questions: 48 scalar count
questions and 52 row-set questions. It supports a multi-perspective comparison
between CHIEF and an adapted BlendSQL implementation
\citep{glenn2024blendsql}. The Text-to-Query evaluation contains $5{,}505$ instances, of which $5{,}004$ have scalar answers and are included in extending evaluation. The remaining 501 instances have row-set answers. 
The filtered hard evaluation contains $1{,}778$ typed-answer questions from six compositional families, supports a hard level comparsion and ablation study, 

\paragraph{Systems.}
\emph{Single-query} generates one SQL query or typed query object and receives no execution result before producing its answer. \emph{Program one-shot} is a stronger control: it generates an entire sequence of primitive tool calls and a final scalar expression in one response. The resulting program can express multiple database calls, but its intermediate outputs are not returned to the model. Therefore, the
comparison between \system{} and program one-shot separates the effect of execution feedback from the ability to express a multi-call plan. Unless otherwise stated, all query-authoring systems use GPT-5 mini, the same PostgreSQL and Elasticsearch snapshots, the same entity resources, and the same primitive executors. Full-set results use one run per question.

\paragraph{Metrics.}
Counts require exact integer equality. Row-set precision, recall, and F1 are computed per question and macro-averaged. Under the current bounded return policy, these metrics measure the quality of returned identifiers rather than complete cohort recovery. On the hard set, integer predictions are rounded and matched exactly; a floating-point answer is
correct within $\max(0.5,0.01|y|)$; and strings use normalized
case-insensitive matching. Execution success indicates that a query or program completes without a recorded backend exception and does not imply answer correctness. Token totals include recorded model input and output across tool turns and retries. Runtime is runner wall-clock time, not a controlled measure of database compute.

For paired comparisons, we use $50{,}000$ question-level bootstrap resamples. Exact McNemar tests and discordant-pair counts are reported in the supplement.

\subsection{RQ1: Query Authoring versus LLM-over-Rows}

Table~\ref{tab:aligned} reports the aligned 100-question comparison.
CHIEF answers all 48 scalar questions exactly, whereas BlendSQL
answers 12. The difference is also visible on row-set questions: our agent reaches $0.987$ precision, $0.197$ recall, and $0.305$ F1, compared with $0.486$, $0.017$, and $0.032$ for BlendSQL. The high precision shows that identifiers returned by CHIEF are usually
correct. However, neither method recovers a complete gold set on any of the 52 questions. The result therefore supports cleaner partial row sets, not exhaustive cohort retrieval.
The main efficiency advantage is at the LLM layer. Across the same 100 questions, CHIEF uses 0.722M model tokens, compared with 54.392M for BlendSQL, a $75.3\times$ reduction. BlendSQL applies model-based operations to surviving rows, whereas CHIEF delegates note search, cohort construction, joins, and aggregation to PostgreSQL and Elasticsearch. The agent is nevertheless 10.4 minutes slower in the
recorded run because its calls are sequential. 

We treat SUQL as a separate feasibility diagnostic rather than an accuracy baseline. One note-heavy query over a 1,500-note sample consumes approximately 975K model tokens and does not return a valid result in our adapted setup. This observation illustrates the possible cost of model-side row interpretation, but one sampled query does not establish
SUQL's general accuracy or corpus-scale behavior.

\subsection{Extended Evaluation Across Execution Routes}
\label{sec:extended-route-eval}

Table~\ref{tab:5kroute} extends the comparison to the $5{,}004$ scalar questions in the Text-to-Query collection. Overall, CHIEF reaches $0.984$ count accuracy, compared with $0.954$ for single-query generation. The three-point average improvement is modest because several routes are close to saturation, but the route-level
results show that the value of interaction is not uniform.
\begin{figure*}[t]
\centering
\includegraphics[width=0.96\textwidth]{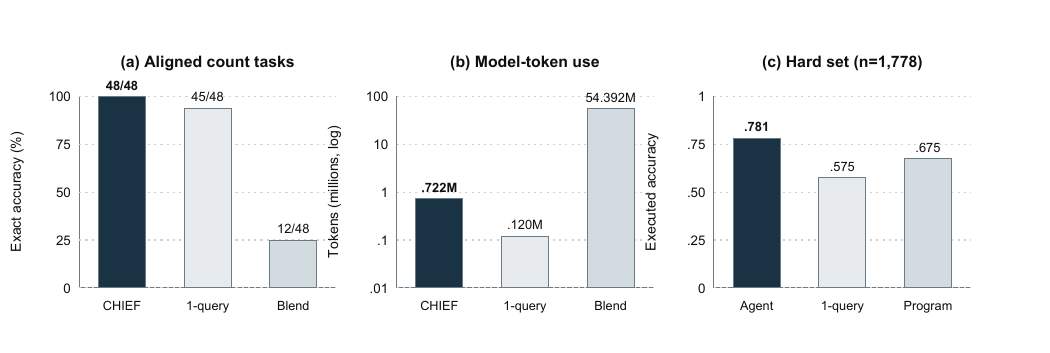}
\caption{Summary of the central empirical comparisons. Panels (a)--(b)
report exact count accuracy and recorded LLM-token use for CHIEF, 1-query, and BlendSQL on the aligned 100-question evaluation.
Panel (c) reports executed-answer accuracy on the filtered
1,778-question hard set. Token use measures LLM inference and excludes
database compute and infrastructure cost.}
\label{fig:results-overview}
\end{figure*}
\begin{table}[t]
\centering
\caption{Count accuracy on $5{,}004$ scalar questions from the filtered
$5{,}505$-instance Text-to-Query collection. The 501 row-set questions
are excluded from this table.}
\label{tab:5kroute}
\small
\setlength{\tabcolsep}{3.2pt}
\begin{tabular}{@{}lrrrr@{}}
\toprule
Route & $n$ & CHIEF & 1-query & $\Delta$ \\
\midrule
Structured-Only
    & 400   & \textbf{0.988} & 0.860 & $+0.128$ \\
Note-Only
    & 404   & 1.000 & 1.000 & $+0.000$ \\
Structured$\rightarrow$Note
    & 1,000 & \textbf{0.982} & 0.972 & $+0.010$ \\
Note$\rightarrow$Structured
    & 1,000 & \textbf{0.979} & 0.978 & $+0.001$ \\
Parallel-Fusion
    & 2,000 & \textbf{0.984} & 0.946 & $+0.038$ \\
Temporal-Aggregation
    & 200   & \textbf{0.980} & 0.920 & $+0.060$ \\
\midrule
\textbf{Overall}
    & \textbf{5,004} & \textbf{0.984} & 0.954 & $+0.030$ \\
\bottomrule
\end{tabular}
\end{table}
The largest gain occurs on Structured-Only questions. These questions indicate that execution feedback helps the agent repair malformed SQL, incorrect schema references, or an initially incomplete relational query. The second
largest gain occurs on Temporal-Aggregation, where correct SQL often depends on placing temporal conditions, grouping, and counting semantics in the appropriate part of the query.
Parallel-Fusion shows a smaller but still meaningful improvement. These
questions require independently grounded structured and note-side quantities before applying a set operation. In contrast, both systems solve Note-Only questions exactly, and their results are nearly identical
on the two directed hybrid routes. Once the relevant entity and execution order are clear, a single generated plan is often sufficient for these routes. The overall improvement therefore comes mainly from query repair and multi-branch composition rather than from a uniform gain on every hybrid question. Execution succeeds on $99.95\%$ of the agent attempts and $97.95\%$ of
the single-query attempts. The difference in execution success explains part of the accuracy gain, especially on Structured-Only and
Temporal-Aggregation questions.

\subsection{RQ2: Does Intermediate Execution Matter?}

Table~\ref{tab:hard} compares the interactive agent with the two one-shot
controls. Single-query generation is strongest when the answer can be
expressed as one self-contained relational statement. It outperforms the
agent on multi-diagnosis AND/OR questions, where one SQL
\texttt{INTERSECT} or \texttt{UNION} avoids errors introduced by
stepwise decomposition. It also slightly outperforms the agent on 30-day
readmission, showing that additional interaction does not automatically
improve a difficult temporal self-join.
\begin{figure}[t]
    \centering
    \includegraphics[width=\columnwidth]
        {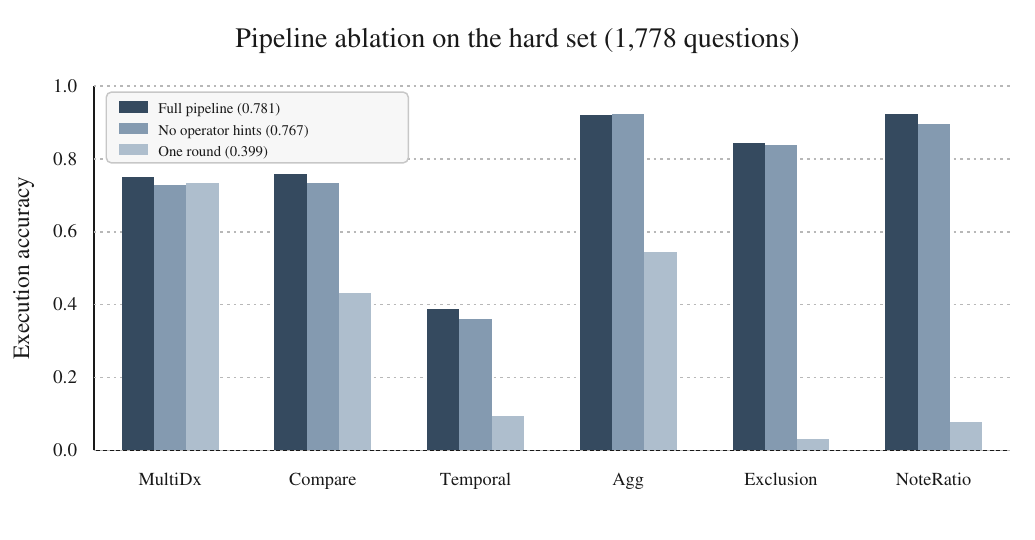}
    \caption{Per-family pipeline ablation on the filtered 1,778-question hard set. Removing explicit operator hints causes only small changes, whereas restricting the agent to one tool round produces the largest accuracy losses on cross-store arithmetic and aggregation questions.}
    \label{fig:ablation-supp}
\end{figure}
\begin{table}[t]
\centering
\caption{Executed-answer accuracy on the filtered 1,778-question hard
set. Program one-shot can emit multiple calls but receives no
intermediate execution feedback.}
\label{tab:hard}
\small
\setlength{\tabcolsep}{3.5pt}
\begin{tabular}{@{}lccc@{}}
\toprule
Family & CHIEF & 1-query & Program \\
\midrule
Multi-diagnosis AND/OR
    & 0.749 & \textbf{0.890} & 0.596 \\
Count difference
    & \textbf{0.757} & 0.604 & 0.658 \\
30-day readmission
    & 0.387 & \textbf{0.410} & 0.302 \\
Grouped \texttt{argmax} / mean
    & \textbf{0.921} & 0.899 & 0.813 \\
Exclusion
    & \textbf{0.842} & 0.000 & 0.788 \\
Note percentage
    & \textbf{0.923} & 0.009 & 0.833 \\
\midrule
\textbf{Overall}
    & \textbf{0.781} & 0.575 & 0.675 \\
\bottomrule
\end{tabular}
\end{table}
The opposite pattern appears when an answer depends on separately
grounded cross-store quantities. Exclusion requires $|C|$ and
$|C\cap N|$, while note percentage requires
$100|C\cap N|/|C|$. A single-query output cannot naturally represent
both backend calls and their final composition, explaining its near-zero
accuracy on these two families.
Program one-shot removes this expressiveness disadvantage and reaches
$0.675$ overall. It recovers most exclusion and note-percentage
questions, showing that much of the gap against single-query generation
comes from the single-query restriction. The agent nevertheless reaches
$0.781$, exceeding program one-shot by 10.6 percentage points. The
paired 95\% confidence interval is $[0.086,0.127]$. Because both methods
can express the same primitive calls, the remaining difference is
consistent with the value of intermediate execution: the agent can
inspect an empty cohort, repair invalid SQL, revise an entity mapping, or
retrieve a missing operand before composing the final answer.

Table~\ref{tab:ablation} further separates operator instructions from iterative observation. Removing explicit formulas reduces accuracy only slightly, from $0.781$ to $0.767$, and the paired confidence interval $[-0.003,0.033]$ includes zero. The average number of calls nevertheless rises from 3.19 to 3.40. Operator hints therefore shorten some execution paths, but they do not provide the main capability. Figure~\ref{fig:ablation-supp} shows that the full pipeline achieves 0.781 accuracy, while removing explicit operator hints causes only a small decline to 0.767. These results indicate that iterative execution with intermediate feedback is the main source of the agent’s advantage.
\begin{table}[t]
\centering
\caption{Pipeline ablations on the filtered hard set. Calls denote model
API calls per question.}
\label{tab:ablation}
\small
\setlength{\tabcolsep}{4.5pt}
\begin{tabular}{@{}lrrr@{}}
\toprule
Configuration & Accuracy & Tokens & Calls \\
\midrule
Full agent
    & \textbf{0.781} & 24.8M & 3.19 \\
No operator hints
    & 0.767 & 24.9M & 3.40 \\
One tool round
    & 0.399 & 6.0M & 1.99 \\
\bottomrule
\end{tabular}
\end{table}

Restricting the agent to one tool round has a much larger effect: accuracy falls to $0.399$, with a paired difference of $0.382$ and a 95\% interval of $[0.356,0.407]$. The reduction is concentrated in questions that require several dependent quantities. A one-round plan may choose the correct arithmetic operation but cannot repair a missing or incorrectly grounded operand after execution.

\subsection{RQ3: Robustness and Boundaries}

The benefit of interaction depends on the generation model. On a filtered 330-question subset, agent/program accuracy is
$0.794/0.718$ with GPT-5 mini, $0.715/0.752$ with GPT-4.1, and
$0.821/0.815$ with Claude Opus 4.8. Intermediate feedback therefore helps GPT-5 mini, is worse than one-shot program generation with GPT-4.1, and is nearly neutral with Claude. The agent loop is most useful when the underlying model cannot reliably produce a complete program in one response. Small variation in aggregate accuracy also hides substantial per-question instability. On the filtered 330-question subset, 72 agent questions ($21.8\%$) and 89 program questions ($27.0\%$) change correctness across runs. A stable mean score should therefore not be interpreted as deterministic behavior on individual questions. Execution depth identifies where the system struggles. Two and
three-call questions have similar accuracy ($0.808$ and $0.823$), whereas questions requiring at least five calls fall to $0.560$. Temporal questions account for many long traces: their two-call cases reach $0.742$, compared with $0.333$ for cases requiring at least five calls. This is descriptive rather than causal. Difficult questions create more repair attempts, and those questions are more likely to fail.

Supplementary experiments show that route guidance and the optional verifier do not improve answer accuracy directly, but it also a necessary step to help plan build, especially in a multi-iteration conversion situation. The observed gain is therefore concentrated in the core execution loop rather than in route prediction, additional prompt formulas, or final trace checks. Overall, interactive query authoring is most useful when a compact model must ground several dependent quantities or need to revise them after execution. It is less useful for atomic SQL operations when the one-shot program generator is already strong.

\section{Conclusion}
\system\ improves scalar cross-store query execution by allowing a compact
model to inspect and repair intermediate database results. On the
filtered hard set, it outperforms a program-emitting one-shot by 10.6
percentage points, although the benefit depends on the underlying model
and does not extend uniformly to simple single-query tasks. The system
is substantially more token-efficient than row-level LLM execution, but
low row-set recall, literal mention semantics, and template-overlapping
splits limit the current evidence.

\bibliography{references}

@inproceedings{pampari-etal-2018-emrqa,
    title = "emr{QA}: A Large Corpus for Question Answering on Electronic Medical Records",
    author = "Pampari, Anusri  and
      Raghavan, Preethi  and
      Liang, Jennifer  and
      Peng, Jian",
    editor = "Riloff, Ellen  and
      Chiang, David  and
      Hockenmaier, Julia  and
      Tsujii, Jun{'}ichi",
    booktitle = "Proceedings of the 2018 Conference on Empirical Methods in Natural Language Processing",
    month = oct # "-" # nov,
    year = "2018",
    address = "Brussels, Belgium",
    publisher = "Association for Computational Linguistics",
    url = "https://aclanthology.org/D18-1258/",
    doi = "10.18653/v1/D18-1258",
    pages = "2357--2368",
}

@inproceedings{wang2020text,
  title={Text-to-SQL Generation for Question Answering on Electronic Medical Records},
  author={Wang, Ping and Shi, Tian and Reddy, Chandan K},
  booktitle={Proceedings of The Web Conference 2020},
  pages={350--361},
  year={2020}
}

@article{PhysioNet-mimiciv-3.1,
  author  = {Johnson, Alistair and
             Bulgarelli, Lucas and
             Pollard, Tom and
             Gow, Brian and
             Moody, Benjamin and
             Horng, Steven and
             Celi, Leo Anthony and
             Mark, Roger},
  title   = {{MIMIC-IV}},
  journal = {PhysioNet},
  year    = {2024},
  month   = oct,
  note    = {Version 3.1},
  doi     = {10.13026/kpb9-mt58},
  url     = {https://doi.org/10.13026/kpb9-mt58}
}

@article{PhysioNet-mimic-iv-note-2.2,
  author  = {Johnson, Alistair and
             Pollard, Tom and
             Horng, Steven and
             Celi, Leo Anthony and
             Mark, Roger},
  title   = {{MIMIC-IV-Note}: Deidentified Free-Text Clinical Notes},
  journal = {PhysioNet},
  year    = {2023},
  month   = jan,
  note    = {Version 2.2},
  doi     = {10.13026/1n74-ne17},
  url     = {https://doi.org/10.13026/1n74-ne17}
}

@inproceedings{mao-etal-2024-enhancing,
  title     = {Enhancing Text-to-{SQL} Parsing through Question Rewriting and Execution-Guided Refinement},
  author    = {Mao, Wenxin and
               Wang, Ruiqi and
               Guo, Jiyu and
               Zeng, Jichuan and
               Gao, Cuiyun and
               Han, Peiyi and
               Liu, Chuanyi},
  booktitle = {Findings of the Association for Computational Linguistics: ACL 2024},
  month     = aug,
  year      = {2024},
  address   = {Bangkok, Thailand},
  publisher = {Association for Computational Linguistics},
  pages     = {2009--2024},
  doi       = {10.18653/v1/2024.findings-acl.120},
  url       = {https://aclanthology.org/2024.findings-acl.120/}
}

@inproceedings{shi-etal-2024-ehragent,
  title     = {{EHRAgent}: Code Empowers Large Language Models for Few-Shot Complex Tabular Reasoning on Electronic Health Records},
  author    = {Shi, Wenqi and
               Xu, Ran and
               Zhuang, Yuchen and
               Yu, Yue and
               Zhang, Jieyu and
               Wu, Hang and
               Zhu, Yuanda and
               Ho, Joyce C. and
               Yang, Carl and
               Wang, May Dongmei},
  booktitle = {Proceedings of the 2024 Conference on Empirical Methods in Natural Language Processing},
  month     = nov,
  year      = {2024},
  address   = {Miami, Florida, USA},
  publisher = {Association for Computational Linguistics},
  pages     = {22315--22339},
  doi       = {10.18653/v1/2024.emnlp-main.1245},
  url       = {https://aclanthology.org/2024.emnlp-main.1245/}
}

@inproceedings{liu2024suql,
  title     = {{SUQL}: Conversational Search over Structured and Unstructured Data with Large Language Models},
  author    = {Liu, Shicheng and
               Xu, Jialiang and
               Tjangnaka, Wesley and
               Semnani, Sina and
               Yu, Chen and
               Lam, Monica},
  booktitle = {Findings of the Association for Computational Linguistics: NAACL 2024},
  month     = jun,
  year      = {2024},
  address   = {Mexico City, Mexico},
  publisher = {Association for Computational Linguistics},
  pages     = {4535--4555},
  doi       = {10.18653/v1/2024.findings-naacl.283},
  url       = {https://aclanthology.org/2024.findings-naacl.283/}
}

@inproceedings{glenn2024blendsql,
  title     = {{BlendSQL}: A Scalable Dialect for Unifying Hybrid Question Answering in Relational Algebra},
  author    = {Glenn, Parker and
               Dakle, Parag and
               Wang, Liang and
               Raghavan, Preethi},
  booktitle = {Findings of the Association for Computational Linguistics: ACL 2024},
  month     = aug,
  year      = {2024},
  address   = {Bangkok, Thailand},
  publisher = {Association for Computational Linguistics},
  pages     = {453--466},
  doi       = {10.18653/v1/2024.findings-acl.25},
  url       = {https://aclanthology.org/2024.findings-acl.25/}
}

@inproceedings{lee2025hybgrag,
  title     = {{HybGRAG}: Hybrid Retrieval-Augmented Generation on Textual and Relational Knowledge Bases},
  author    = {Lee, Meng-Chieh and
               Zhu, Qi and
               Mavromatis, Costas and
               Han, Zhen and
               Adeshina, Soji and
               Ioannidis, Vassilis N. and
               Rangwala, Huzefa and
               Faloutsos, Christos},
  booktitle = {Proceedings of the 63rd Annual Meeting of the Association for Computational Linguistics (Volume 1: Long Papers)},
  month     = jul,
  year      = {2025},
  address   = {Vienna, Austria},
  publisher = {Association for Computational Linguistics},
  pages     = {879--893},
  doi       = {10.18653/v1/2025.acl-long.43},
  url       = {https://aclanthology.org/2025.acl-long.43/}
}

@inproceedings{chen-etal-2020-hybridqa,
  title     = {{HybridQA}: A Dataset of Multi-Hop Question Answering over Tabular and Textual Data},
  author    = {Chen, Wenhu and
               Zha, Hanwen and
               Chen, Zhiyu and
               Xiong, Wenhan and
               Wang, Hong and
               Wang, William Yang},
  booktitle = {Findings of the Association for Computational Linguistics: EMNLP 2020},
  month     = nov,
  year      = {2020},
  address   = {Online},
  publisher = {Association for Computational Linguistics},
  pages     = {1026--1036},
  doi       = {10.18653/v1/2020.findings-emnlp.91},
  url       = {https://aclanthology.org/2020.findings-emnlp.91/}
}

@inproceedings{chen2021ottqa,
  title     = {Open Question Answering over Tables and Text},
  author    = {Chen, Wenhu and
               Chang, Ming-Wei and
               Schlinger, Eva and
               Wang, William Yang and
               Cohen, William W.},
  booktitle = {International Conference on Learning Representations},
  year      = {2021},
  url       = {https://openreview.net/forum?id=MmCRswl1UYl}
}

@inproceedings{lee-etal-2022-ehrsql,
  title     = {{EHRSQL}: A Practical Text-to-{SQL} Benchmark for Electronic Health Records},
  author    = {Lee, Gyubok and
               Hwang, Hyeonji and
               Bae, Seongsu and
               Kwon, Yeonsu and
               Shin, Woncheol and
               Yang, Seongjun and
               Seo, Minjoon and
               Kim, Jong-Yeup and
               Choi, Edward},
  booktitle = {Advances in Neural Information Processing Systems},
  volume    = {35},
  pages     = {15589--15601},
  publisher = {Curran Associates, Inc.},
  year      = {2022},
  url       = {https://proceedings.neurips.cc/paper_files/paper/2022/hash/643e347250cf9289e5a2a6c1ed5ee42e-Abstract-Datasets_and_Benchmarks.html}
}

@inproceedings{sivasubramaniam2024sm3,
  title     = {{SM3}-Text-to-Query: Synthetic Multi-Model Medical Text-to-Query Benchmark},
  author    = {Sivasubramaniam, Sithursan and
               Osei-Akoto, Cedric and
               Zhang, Yi and
               Stockinger, Kurt and
               F{\"u}rst, Jonathan},
  booktitle = {Advances in Neural Information Processing Systems},
  volume    = {37},
  pages     = {88627--88663},
  publisher = {Curran Associates, Inc.},
  year      = {2024},
  doi       = {10.52202/079017-2812},
  url       = {https://proceedings.neurips.cc/paper_files/paper/2024/hash/a182a8e6ebc91728b6e6b6382c9f7b1e-Abstract-Datasets_and_Benchmarks_Track.html}
}

@inproceedings{bardhan-etal-2022-drugehrqa,
  title     = {{DrugEHRQA}: A Question Answering Dataset on Structured and Unstructured Electronic Health Records for Medicine Related Queries},
  author    = {Bardhan, Jayetri and
               Colas, Anthony and
               Roberts, Kirk and
               Wang, Daisy Zhe},
  booktitle = {Proceedings of the Thirteenth Language Resources and Evaluation Conference},
  month     = jun,
  year      = {2022},
  address   = {Marseille, France},
  publisher = {European Language Resources Association},
  pages     = {1083--1097},
  url       = {https://aclanthology.org/2022.lrec-1.117/}
}

@inproceedings{kweon-etal-2024-ehrnoteqa,
  title     = {{EHRNoteQA}: An {LLM} Benchmark for Real-World Clinical Practice Using Discharge Summaries},
  author    = {Kweon, Sunjun and
               Kim, Jiyoun and
               Kwak, Heeyoung and
               Cha, Dongchul and
               Yoon, Hangyul and
               Kim, Kwanghyun and
               Yang, Jeewon and
               Won, Seunghyun and
               Choi, Edward},
  booktitle = {Advances in Neural Information Processing Systems},
  volume    = {37},
  pages     = {124575--124611},
  publisher = {Curran Associates, Inc.},
  year      = {2024},
  doi       = {10.52202/079017-3958},
  url       = {https://proceedings.neurips.cc/paper_files/paper/2024/hash/e15c4afff22f12c4986c1fcb4e941e03-Abstract-Datasets_and_Benchmarks_Track.html}
}

@article{bardhan-etal-2024-ehrqasurvey,
  title   = {Question Answering for Electronic Health Records: Scoping Review of Datasets and Models},
  author  = {Bardhan, Jayetri and
             Roberts, Kirk and
             Wang, Daisy Zhe},
  journal = {Journal of Medical Internet Research},
  volume  = {26},
  pages   = {e53636},
  month   = oct,
  year    = {2024},
  doi     = {10.2196/53636},
  url     = {https://www.jmir.org/2024/1/e53636}
}

@article{johnson2023mimiciv,
  title = {{MIMIC-IV}, a freely accessible electronic health record dataset},
  author = {Johnson, Alistair E. W. and Bulgarelli, Lucas and Shen, Lu and Gayles, Alvin and Shammout, Ayad and Horng, Steven and Pollard, Tom J. and Hao, Sicheng and Moody, Benjamin and Gow, Brian and Lehman, Li-wei H. and Celi, Leo Anthony and Mark, Roger G.},
  journal = {Scientific Data},
  volume = {10},
  number = {1},
  pages = {1},
  year = {2023},
  publisher = {Nature Publishing Group},
  doi = {10.1038/s41597-022-01899-x}
}

\appendix
\clearpage
\appendix

\section{Supplement Overview}
\label{app:overview}

This supplement provides the benchmark, implementation, and evaluation
details omitted from the main paper. ``Benchmark Construction and Task
Semantics'' describes benchmark composition, construction, answer semantics,
quality control, and representative questions. ``Tool Interfaces, Model
Settings, and Artifact Provenance'' documents the execution interfaces,
randomness, and frozen artifacts. ``Extended Results'' provides route-level
results, paired uncertainty, row-set analysis, template-level results, and
execution-depth analysis. ``Robustness and Diagnostic Analyses'' reports
cross-model, unimodal, repeatability, routing, verifier, and capability-audit
results. ``Artifact, Reproduction, and Analysis Boundary'' defines the
release and reproduction scope.

\paragraph{Summary.}
The supplement separates results that support the main claims from
post-hoc diagnostics. Headline comparisons use the filtered
$5{,}505$-instance text-to-query collection and the filtered
$1{,}778$-question hard set. Results from the capability audit are
reported as in-sample diagnostics rather than held-out estimates.

\section{Benchmark Construction and Task Semantics}
\label{app:benchmark}

\subsection{Complete Benchmark Composition}

Table~\ref{tab:fullcomposition} expands the benchmark summary from the
main paper. The curated and text-to-query collections are organized by
six execution routes. The hard collection is instead grouped by the
operation that determines the final answer. The three collections contain
$7{,}883$ question--program instances in total.

\begin{table*}[t]
\centering
\caption{Complete benchmark composition. Counts denote
question--program instances in the filtered benchmark release.}
\label{tab:fullcomposition}
\small
\setlength{\tabcolsep}{8pt}
\renewcommand{\arraystretch}{1.06}
\begin{tabular}{@{}llrl@{}}
\toprule
Collection & Route or family & Instances & Output type \\
\midrule
\multirow{6}{*}{Curated route (600)}
& Structured-Only & 100 & integer / row set \\
& Note-Only & 100 & integer / row set \\
& Structured$\rightarrow$Note & 100 & integer / row set \\
& Note$\rightarrow$Structured & 100 & integer / row set \\
& Parallel-Fusion & 100 & integer \\
& Temporal-Aggregation & 100 & integer / row set \\
\midrule
\multirow{6}{*}{Text-to-query (5,505)}
& Structured-Only & 600 & integer / row set \\
& Note-Only & 505 & integer / row set \\
& Structured$\rightarrow$Note & 1,000 & integer \\
& Note$\rightarrow$Structured & 1,000 & integer \\
& Parallel-Fusion & 2,000 & integer \\
& Temporal-Aggregation & 400 & integer / row set \\
\midrule
\multirow{6}{*}{Hard compositional (1,778)}
& Multi-diagnosis AND/OR & 446 & integer \\
& Absolute count difference & 222 & integer \\
& 30-day readmission & 222 & integer \\
& Grouped \texttt{argmax} / mean & 444 & string / float \\
& Exclusion $|C|-|C\cap N|$ & 222 & integer \\
& Note percentage $100|C\cap N|/|C|$ & 222 & float \\
\midrule
\multicolumn{2}{@{}l}{\textbf{Total}} & \textbf{7,883} & \\
\bottomrule
\end{tabular}
\end{table*}

\subsection{Program-First Construction and Splitting}

The curated route set is assembled by
\texttt{benchmark/assemble\_6route.py}. The script fixes the Python
random seed to 42 and constructs 100 instances for each route. The
100/500 development/test split is produced by
\texttt{benchmark/make\_split.py}, also with seed 42. Within each route,
the splitter alternates answer-format groups when selecting development
instances.

The split is question-level rather than template-level. It does not
group instances by diagnosis, note concept, source template, patient, or
admission. Development and test instances may therefore share program
structures and entity types. The current split evaluates execution over
known program families; it does not establish generalization to unseen
program structures.

The larger collections are generated by
\texttt{benchmark/gen\_5k.py} and
\texttt{benchmark/gen\_hard.py}. The hard generator initially constructs
nine templates. The filtered release removes the H8
admission-year-plus-note template because independently shifted
MIMIC-IV calendar years should not be interpreted as a shared real-world
calendar across patients. The final hard set retains eight templates,
grouped into six evaluation families.

The hard-set generator uses natural diagnosis names whose associated
cohorts contain between 500 and 250,000 admissions. Gold answers are
computed by the canonical executor using the same note aliases, ICD
long-title mapping, counting units, and typed output rules made available
to the evaluated systems.

\subsection{Gold-Answer Semantics}

\paragraph{Count and set units.}
Each instance records its answer unit. Note counts use distinct
\texttt{note\_id} values, admission counts use distinct non-null
\texttt{hadm\_id} values, and patient counts use distinct
\texttt{subject\_id} values. This prevents several notes from the same
admission from being counted as several admissions.

\paragraph{Compositional operators.}
Note percentages are defined as
\begin{equation}
100\frac{|C\cap N|}{|C|},
\end{equation}
where $C$ is a structured admission cohort and $N$ is the set of
admissions whose linked notes satisfy the fixed mention predicate.
Percentages are rounded to two decimal places. Exclusion questions use
\begin{equation}
|C|-|C\cap N|.
\end{equation}
Absolute count-difference questions compare two independently constructed
cohorts. For grouped \texttt{argmax} questions, the ordering in the
reference SQL provides deterministic tie-breaking.

\paragraph{Temporal semantics.}
A 30-day readmission is a later admission for the same patient whose
admission time occurs after the earlier discharge and no more than
30 days later. This within-patient interval remains meaningful under
MIMIC-IV date shifting. Questions that compare absolute shifted years
across patients are excluded from the filtered hard set.

\paragraph{Note semantics.}
The Elasticsearch predicate measures exact phrase occurrence after alias
expansion. It does not detect negation, uncertainty, historical status,
or experiencer. Consequently, a negated phrase can satisfy the
predicate. Throughout the paper, this operation is described as a
\emph{note mention} rather than confirmation that a clinical condition
is present.

\subsection{Quality Control}

Every reference query or typed plan is executed before inclusion, and
its typed result is stored as the gold answer. The construction pipeline
checks backend execution, output type, answer unit, identifier
normalization, and serialization.

An automated review marked 534 of the 600 curated questions (89\%) as
passing. Engineering triage divided the 66 flags into 28 disagreements
about negated mentions, 10 concerns about ICD formatting, and 28
concerns about temporal or aggregation wording. These flags were used
for error discovery rather than as replacements for executable gold.

Two reviewers, each with more than five years of relevant experience, independently reviewed all 66 flagged items. They agreed on 63 of 66 items (95.5\% exact agreement). The three disagreements were resolved by joint adjudication; each concerned documented literal-match, ICD-formatting, or temporal/aggregation semantics rather than an execution or gold-answer defect. All 66 flagged questions were therefore retained, with no deletions or replacements, so the final curated set remains 600 questions ($534+66$). This targeted review improves engineering quality but is not equivalent to a full, clinician-authored validation of the benchmark.

\subsection{Representative Questions}

Table~\ref{tab:examples} illustrates the six execution routes and six
hard families. The examples contain no note text, patient identifier, or
admission identifier.

\begin{table*}[t]
\centering
\caption{Representative paraphrased questions. PG denotes PostgreSQL and
ES denotes Elasticsearch.}
\label{tab:examples}
\footnotesize
\setlength{\tabcolsep}{4pt}
\renewcommand{\arraystretch}{1.08}
\begin{tabular}{@{}p{0.19\textwidth}lp{0.55\textwidth}p{0.14\textwidth}@{}}
\toprule
Route / family & Stores & Example question & Answer unit \\
\midrule
Structured-Only
& PG
& Which admissions had a diagnosis of atrial fibrillation?
& admission set \\
Note-Only
& ES
& Which notes mention fever?
& note set \\
Structured$\rightarrow$Note
& PG$\rightarrow$ES
& Among admissions with esophageal reflux, which notes mention edema?
& note set \\
Note$\rightarrow$Structured
& ES$\rightarrow$PG
& For notes mentioning cough, which linked admissions also had
  esophageal reflux?
& admission set \\
Parallel-Fusion
& PG$+$ES
& How many admissions either have hyperlipidemia or a note mentioning
  fever?
& integer \\
Temporal-Aggregation
& PG
& How many admissions with esophageal reflux are there for each
  insurance type?
& grouped rows \\
\midrule
Multi-diagnosis AND/OR
& PG
& How many admissions had either gout or leukocytosis?
& integer \\
Absolute count difference
& PG
& What is the absolute difference between the admission counts for
  glaucoma and hypoxemia?
& integer \\
30-day readmission
& PG
& How many patients with a qualifying admission were readmitted within
  30 days?
& integer \\
Grouped \texttt{argmax}
& PG
& For admissions with gout, which insurance type is most common?
& string \\
Note percentage
& PG$+$ES
& What percentage of gout admissions have a note mentioning weakness?
& float \\
Exclusion
& PG$+$ES
& How many gout admissions do not have a note mentioning aphasia?
& integer \\
\bottomrule
\end{tabular}
\end{table*}

\subsection{Dataset Access and Availability}

All existing datasets used in this work are publicly available for
research through PhysioNet. Specifically, we use MIMIC-IV v3.1 and
MIMIC-IV-Note v2.2
\citep{PhysioNet-mimiciv-3.1,PhysioNet-mimic-iv-note-2.2}.
Access requires PhysioNet credentialing, completion of the required
human-subjects training, and acceptance of the applicable data-use
agreement. Thus, the datasets are publicly accessible under controlled
research access rather than as unrestricted downloads. No private
institutional dataset is used.

To respect these access conditions, the released artifact does not
contain raw notes, unrestricted patient-level records, or MIMIC
identifiers. Credentialed users reconstruct database-dependent
questions and reference answers locally using the released generation,
loading, and execution scripts. All benchmark components that do not
contain restricted MIMIC-derived information---including templates,
program schemas, route labels, evaluation definitions, and
reconstruction code---are included in the public artifact.

\paragraph{Section summary.}
MIMIC-XQ uses database-executed gold programs and explicit answer units. Its
main strengths are deterministic execution and controlled cross-store
composition. Its main benchmark limitations are template-overlapping
splits, literal mention semantics, and a support threshold that favors
frequent, nonempty cohorts.

\section{System and Evaluation Protocol}
\label{app:protocol}

\subsection{Tool Contracts}

Table~\ref{tab:tools} gives the implemented interfaces. Aggregate counts
are computed over complete backend results. Row caps apply to records
returned by the tools and to the bounded row-set evaluation; they do not
limit the internal sets used to compute aggregate counts.

\begin{table*}[t]
\centering
\caption{Implemented tool contracts. The current row-set evaluation uses
the bounded rows returned by these interfaces.}
\label{tab:tools}
\small
\setlength{\tabcolsep}{5pt}
\renewcommand{\arraystretch}{1.08}
\begin{tabular}{@{}lp{0.28\textwidth}p{0.47\textwidth}r@{}}
\toprule
Tool & Inputs & Output and behavior & Row cap \\
\midrule
\texttt{run\_sql}
& One PostgreSQL query beginning with \texttt{SELECT}
& Applies a keyword-based read-only check; returns rows, total fetched
  row count, and a truncation flag
& 200 \\
\texttt{run\_es}
& Term, note type, and count or row mode
& Returns the matching-note count, distinct linked-admission count, or
  normalized note rows
& 50 \\
\texttt{run\_hybrid}
& Cohort SQL, note term, direction, mode, and optional note type
& Intersects the structured cohort with all ES-matched admission
  identifiers; returns an exact aggregate count or bounded row output
& 30 \\
\bottomrule
\end{tabular}
\end{table*}

The SQL guard is intended to enforce a research-oriented read-only policy,
but it is keyword-based rather than a security-complete SQL parser. The
result of
\texttt{run\_hybrid(..., mode="count")}
is an admission-level intersection. The direction parameter changes the
form of row output but not the counting unit.

\subsection{Prompts, Models, and Randomness}

The default agent is implemented in
\texttt{agent/run\_agent.py}. The hard-set schema prompt and output parser
are in \texttt{baselines/run\_agent\_hard.py}. The single-query and
program-emitting prompts are stored in the corresponding
\texttt{run\_pure\_llm\_*} files. These source files are the authoritative
prompt record.

Experiments identify hosted models by the provider strings
\texttt{gpt-5-mini}, \texttt{gpt-4.1}, and
\texttt{claude-opus-4-8}. The frozen OpenAI runners do not set a
temperature, sampling seed, or explicit decoding limit; provider defaults
therefore apply. Exact hosted-model snapshot identifiers were not stored
in the result JSON. Hardware, operating-system build, and database-server
versions were also not fully preserved.

The full-set experiments use one API run per question. The repeatability
analysis uses independent calls on the same filtered 330-question subset.
It measures practical output variability under provider defaults rather
than seeded deterministic replication.

\subsection{Hyperparameter Search and Selection}

Table~\ref{tab:hyperparameters} reports every model, routing, execution,
and statistical parameter used in the experiments, together with the
values considered and the selection rule. Singleton sets indicate
parameters fixed before evaluation rather than tuned against the test
answers. The agent and one-shot systems use the same hosted model under
provider-default decoding; we did not conduct decoding-parameter
optimization.

\begin{table*}[t]
\centering
\caption{Hyperparameters and development values. ``Fixed'' denotes a
single prespecified value rather than a search.}
\label{tab:hyperparameters}
\small
\setlength{\tabcolsep}{4.2pt}
\resizebox{\textwidth}{!}{%
\begin{tabular}{@{}lllll@{}}
\toprule
Component & Parameter & Values considered & Final value & Selection rule \\
\midrule
Router
& Encoder
& \texttt{BioLinkBERT-base}
& \texttt{BioLinkBERT-base}
& Biomedical-domain encoder; fixed \\

Router
& Learning rate
& $\{2\times10^{-5}\}$
& $2\times10^{-5}$
& Fixed \\

Router
& Batch size
& $\{8\}$
& $8$
& Fixed \\

Router
& Training epochs
& $\{4\}$
& $4$
& Fixed \\

Router
& Maximum sequence length
& $\{128\}$
& $128$
& Fixed \\

Router
& Weight decay
& $\{0.01\}$
& $0.01$
& Fixed \\

Router
& Random seed
& $\{42\}$
& $42$
& Fixed \\

Router
& Checkpoint selection
& Validation after each epoch
& Best checkpoint
& Highest validation macro-F1 \\

Route prior
& Confidence threshold $\tau$
& $\{0.50,0.60,0.70,0.80,0.90,0.95\}$
& $0.70$
& Conservative high-confidence operating point \\

Agent
& Main authoring model
& \texttt{gpt-5-mini}
& \texttt{gpt-5-mini}
& Prespecified for the main comparison \\

Agent
& Temperature / sampling seed
& Provider default
& Provider default
& No decoding search \\

Agent
& Tool-round limit
& Unbounded; $1$ in ablation
& Unbounded
& Continue until the model returns no tool call \\

Verifier
& Maximum retries
& $\{1\}$
& $1$
& Fixed conservative retry limit \\

Execution
& SQL / ES / hybrid row caps
& $\{200\}/\{50\}/\{30\}$
& $200/50/30$
& Fixed context bounds; aggregates use full sets \\

Statistics
& Bootstrap resamples
& $\{50{,}000\}$
& $50{,}000$
& Fixed before analysis \\

Statistics
& Bootstrap seed
& $\{2027\}$
& $2027$
& Fixed before analysis \\
\bottomrule
\end{tabular}
}
\end{table*}

For the route prior, the six confidence thresholds were evaluated only
to characterize the acceptance--coverage trade-off. At
$\tau=0.7$, the router accepts $483/500$ questions and is correct on all
accepted questions. The threshold is not claimed to improve end-to-end
answer accuracy: accepted predictions are supplied only as route priors,
while lower-confidence questions fall back to agent self-routing.
Cross-model experiments are robustness analyses and were not used to
select the principal model or tune its prompts.

\subsection{Artifact-to-Claim Provenance}

All result files in Table~\ref{tab:provenance} are stored under
\texttt{baselines/aligned\_results/}. The database-free audit script
\texttt{scripts/audit\_paper\_claims.py} checks headline values against
the frozen per-question outputs. Confidence intervals and exact tests are
computed from the same outputs without additional model inference.

\begin{table*}[t]
\centering
\caption{Frozen artifacts supporting the quantitative claims. Hard-set
outputs are restricted to the 1,778 retained question identifiers.}
\label{tab:provenance}
\footnotesize
\setlength{\tabcolsep}{4pt}
\renewcommand{\arraystretch}{1.08}
\begin{tabular}{@{}p{0.19\textwidth}p{0.39\textwidth}p{0.34\textwidth}@{}}
\toprule
Claim & Artifact & Fields or recomputation \\
\midrule
Aligned systems
& \path{phase2_agent_20260716_131539.json};
  \path{phase2_blendsql_20260716_124541.json}
& Count correctness, row precision/recall/F1, tokens, and runtime \\
Text-to-query
& \path{gen5k_agent_20260718_045507.json};
  \path{gen5k_purellm_20260718_130553.json}
& $n=5{,}505$; scalar denominator $5{,}004$; route and
  per-question exactness \\
Hard agent / single query
& \path{hard_agent_20260719_010549.json};
  \path{hard_purellm_20260719_003937.json}
& Typed-answer accuracy, model calls, tokens, and latency, filtered to
  the retained 1,778 IDs \\
Hard program
& \path{hard_program_oneshot_gpt5mini_20260724_010110.json}
& Program-emitting one-shot results and paired exactness for the
  retained hard questions \\
Ablations
& \path{hard_ablation_no_guidance_20260722_023108.json};
  \path{hard_ablation_one_round_20260722_032548.json}
& Per-question exactness, tokens, and model calls, filtered to the same
  retained IDs \\
Repeatability
& Three \path{hard_agent_var_*} and three
  \path{hard_program_oneshot_var_*} files
& The same filtered 330 question identifiers across independent calls \\
\bottomrule
\end{tabular}
\end{table*}

\paragraph{Section summary.}
The frozen artifact records prompts, per-question outcomes, tokens, and
model-call counts. It supports paper-to-result auditing and post-hoc
paired analysis. It does not provide exact hosted-model snapshots or a
fully specified machine and database environment, so it is not by
itself an end-to-end reproduction package.

\section{Extended Statistical and Route-Level Results}
\label{app:extended-results}

\subsection{Paired Uncertainty}

Question identifiers are aligned before each comparison. Confidence
intervals are percentile intervals from 50,000 paired question-level
bootstrap resamples with seed 2027. McNemar tests use the exact
two-sided test on discordant outcomes. These analyses quantify
question-sampling uncertainty; they do not measure hosted-model drift or
correct for all possible comparisons.

\begin{table*}[t]
\centering
\caption{Paired accuracy differences. A positive value favors the first
system. ``n.s.'' denotes no significant difference at
$\alpha=0.05$.}
\label{tab:paired}
\small
\setlength{\tabcolsep}{6pt}
\begin{tabular}{@{}llrrrl@{}}
\toprule
System $A$ & System $B$ & $n$ & $\Delta$ accuracy & 95\% CI
& Exact McNemar test \\
\midrule
Agent & BlendSQL, counts
& 48 & 0.750 & [0.625, 0.875] & $p<10^{-10}$ \\
Agent & Single query, text-to-query
& 5,004 & 0.030 & [0.025, 0.036] & $p<0.001$ \\
Agent & Single query, hard
& 1,778 & 0.206 & [0.179, 0.233] & $p<10^{-10}$ \\
Agent & Program one-shot, hard
& 1,778 & 0.106 & [0.086, 0.127] & $p<10^{-10}$ \\
Full agent & No operator hints
& 1,778 & 0.016 & [$-0.003$, 0.033] & n.s. \\
Full agent & One tool round
& 1,778 & 0.382 & [0.356, 0.407] & $p<10^{-10}$ \\
\bottomrule
\end{tabular}
\end{table*}

The program-emitting baseline shows that the hard-set gain is not
explained only by the ability to express several calls. The no-hints
interval crosses zero, so explicit formulas do not provide a reliable
accuracy improvement. In contrast, limiting the agent to one observation
round produces the largest paired reduction.

\subsection{Aligned Row-Set Uncertainty}

\begin{table}[t]
\centering
\caption{Aligned row-set macro metrics and paired bootstrap intervals for
the agent-minus-BlendSQL difference ($n=52$).}
\label{tab:rowci}
\small
\setlength{\tabcolsep}{4pt}
\begin{tabular}{@{}lrrrr@{}}
\toprule
Metric & Agent & BlendSQL & Difference & 95\% CI \\
\midrule
Precision & 0.987 & 0.486 & 0.501 & [0.385, 0.619] \\
Recall & 0.197 & 0.017 & 0.180 & [0.144, 0.217] \\
F1 & 0.305 & 0.032 & 0.273 & [0.222, 0.325] \\
\bottomrule
\end{tabular}
\end{table}

Both systems recover zero complete sets. The intervals show that the
agent reliably improves the correctness and coverage of bounded returns.
However, the absolute recall of 0.197 remains too low to support a claim
of exhaustive cohort recovery.

\subsection{Extended Text-to-Query Results by Route}

Table~\ref{tab:route-5k} gives the route-level breakdown underlying the
large-scale result. Route values are rounded independently; the overall
values are computed from the exact per-question outcomes.

\begin{table}[t]
\centering
\caption{Count accuracy on 5,004 scalar questions from the filtered
5,505-instance text-to-query collection.}
\label{tab:route-5k}
\small
\setlength{\tabcolsep}{3.5pt}
\begin{tabular}{@{}lrrr@{}}
\toprule
Route & $n$ & Agent & Single query \\
\midrule
Structured-Only
& 400 & 0.988 & 0.860 \\
Note-Only
& 404 & 1.000 & 1.000 \\
Structured$\rightarrow$Note
& 1,000 & 0.982 & 0.972 \\
Note$\rightarrow$Structured
& 1,000 & 0.979 & 0.978 \\
Parallel-Fusion
& 2,000 & 0.984 & 0.946 \\
Temporal-Aggregation
& 200 & 0.980 & 0.920 \\
\midrule
\textbf{Overall}
& \textbf{5,004} & \textbf{0.984} & 0.954 \\
\bottomrule
\end{tabular}
\end{table}

Both systems saturate Note-Only questions, and their difference on
Note$\rightarrow$Structured questions is negligible. The largest gains
occur on Structured-Only and Temporal-Aggregation questions, suggesting
that execution feedback is useful for repairing SQL construction,
grouping, and temporal conditions. Parallel-Fusion has a smaller
per-question gain but contributes substantially to the aggregate result
because it contains 2,000 scalar questions.

\subsection{Post-Hoc Results by Program Template}
\label{app:template-stratified}

Table~\ref{tab:hard-template-strata} decomposes the filtered hard set by
generator template. The H8 admission-year-plus-note template is excluded.
H4 is retained because it measures a within-patient 30-day interval.

\begin{table*}[t]
\centering
\caption{Executed-answer accuracy by retained hard-set program template.
Bold indicates the strongest result within each row.}
\label{tab:hard-template-strata}
\small
\setlength{\tabcolsep}{8pt}
\begin{tabular}{@{}llrrrr@{}}
\toprule
ID & Program template & $n$ & Agent & Single query & Program one-shot \\
\midrule
H1 & Diagnosis-set intersection (AND)
& 223 & 0.722 & \textbf{0.879} & 0.596 \\
H2 & Diagnosis-set union (OR)
& 223 & 0.776 & \textbf{0.901} & 0.596 \\
H3 & Absolute cohort-count difference
& 222 & \textbf{0.757} & 0.604 & 0.658 \\
H4 & Within-patient 30-day readmission
& 222 & 0.387 & \textbf{0.410} & 0.302 \\
H5 & Grouped \texttt{argmax}
& 222 & 0.991 & \textbf{1.000} & 0.968 \\
H6 & Mean diagnoses per admission
& 222 & \textbf{0.851} & 0.797 & 0.658 \\
H7 & Diagnosis-cohort note percentage
& 222 & \textbf{0.923} & 0.009 & 0.833 \\
H9 & Diagnosis cohort excluding note matches
& 222 & \textbf{0.842} & 0.000 & 0.788 \\
\midrule
\textbf{Overall} & \textbf{H8 excluded}
& \textbf{1,778} & \textbf{0.781} & 0.575 & 0.675 \\
\bottomrule
\end{tabular}
\end{table*}

The agent's advantage is not uniform. Single-query generation is
strongest on direct diagnosis-set expressions and grouped
\texttt{argmax}, where the entire operation fits naturally in one SQL
statement. The largest agent gains occur on H7 and H9, which require
separately grounded structured and note-side quantities. Program
one-shot recovers much of this structural gap, but the interactive agent
retains gains of 0.090 and 0.054 on these two templates.

Readmission remains difficult for all three systems. This suggests that
within-patient temporal self-joins are a separate unresolved challenge,
rather than a problem solved by adding more interaction.

This decomposition is post hoc. It identifies where systems succeed and
fail but does not establish generalization to unseen templates.

\subsection{Model Calls and Observed Accuracy}

Table~\ref{tab:turns} groups hard-set outcomes by the number of model API
calls. One zero-call failed record is omitted.

\begin{table}[t]
\centering
\caption{Hard-agent accuracy by model API-call depth on the filtered
hard set.}
\label{tab:turns}
\small
\setlength{\tabcolsep}{7pt}
\begin{tabular}{@{}lrrrr@{}}
\toprule
Calls & 2 & 3 & 4 & $\geq5$ \\
\midrule
Questions & 874 & 615 & 70 & 218 \\
Accuracy & 0.808 & 0.823 & 0.786 & 0.560 \\
\bottomrule
\end{tabular}
\end{table}

Two- and three-call cases have similar accuracy. The reduction among
longer traces does not show that additional calls cause errors. Difficult
questions create both more repair attempts and lower accuracy, and the
frozen outputs do not contain enough structured trace information to
separate dependencies, retries, and independent calls.

\paragraph{Section summary.}
The statistical results support a reliable advantage over both one-shot
baselines on the filtered hard set. The advantage is concentrated in
cross-store arithmetic and repairable query construction. Atomic SQL
operations often do not benefit from interaction, row-set recall remains
limited, and longer traces identify difficult questions rather than
providing evidence that additional calls are themselves harmful.

\subsection{Distributional and Statistical Analysis}

All paired analyses first align systems by question identifier. For a
comparison between systems $A$ and $B$, let
$d_i=c_i^{A}-c_i^{B}$, where $c_i\in\{0,1\}$ denotes correctness on
question $i$. We report the mean paired difference
$\bar d=N^{-1}\sum_i d_i$ together with a 95\% percentile confidence
interval obtained from $50{,}000$ paired question-level bootstrap
resamples using seed 2027. Resampling paired question identifiers
preserves the correspondence between the two systems' outcomes.

For binary correctness comparisons, significance is evaluated using the
exact two-sided McNemar test. The test uses the two discordant counts:
$n_{10}$, for questions answered correctly only by system $A$, and
$n_{01}$, for questions answered correctly only by system $B$. This is
appropriate because every evaluated system answers the same questions
and correctness is paired at the question level. We report exact
$p$-values rather than treating question outcomes as independent samples
from different systems.

On the $5{,}004$ scored scalar questions, CHIEF obtains $0.9842$
accuracy compared with $0.9540$ for single-query generation; the paired
difference is significant under the exact McNemar test
($p<0.001$). On the $1{,}778$-question hard set, CHIEF reaches $0.781$,
compared with $0.575$ for single-query generation and $0.675$ for
program one-shot; both paired improvements are significant
($p<0.001$). In contrast, the no-operator-hints interval includes zero,
so the small observed difference is not treated as reliable evidence
that operator hints improve accuracy.

The analysis also includes variation beyond aggregate accuracy.
Route-, family-, and program-template-level results expose
heterogeneous performance across question structures. In the
repeatability analysis on the filtered 330-question subset, 72 agent
questions (21.8\%) and 89 program-one-shot questions (27.0\%) change
correctness across three independent hosted-model runs. These repeated
runs measure practical API-output variability under provider-default
decoding rather than seeded deterministic variance.

The bootstrap intervals quantify uncertainty from sampling questions
from the evaluated benchmark. They do not capture future hosted-model
drift and are not corrected for every post-hoc subgroup comparison.
Accordingly, subgroup results are interpreted as diagnostic unless they
correspond to a prespecified headline comparison.
\section{Robustness and Negative Results}
\label{app:robustness}

\subsection{Cross-Model and Unimodal Controls}

Table~\ref{tab:robustness} compares the agent and program-emitting
baseline on a filtered, balanced 330-question subset. It also reports
single-store controls on 180 cross-store questions.

\begin{table}[t]
\centering
\caption{Executed-answer accuracy in cross-model and unimodal
diagnostics.}
\label{tab:robustness}
\small
\setlength{\tabcolsep}{4pt}
\begin{tabular}{@{}lrr@{}}
\toprule
Setting & Agent & Program \\
\midrule
GPT-5 mini (330) & 0.794 & 0.718 \\
GPT-4.1 (330) & 0.715 & 0.752 \\
Claude Opus 4.8 (330) & 0.821 & 0.815 \\
\midrule
\multicolumn{3}{@{}l}{\textit{Cross-store subset (180); agent tools}} \\
SQL-only & 0.072 & -- \\
Elasticsearch-only & 0.011 & -- \\
Full hybrid & 0.772 & -- \\
\bottomrule
\end{tabular}
\end{table}

The value of interaction is model-dependent. It benefits GPT-5 mini,
underperforms one-shot program generation with GPT-4.1, and is nearly
neutral with Claude Opus 4.8. The unimodal controls show a different
pattern: restricting the system to either SQL or Elasticsearch causes a
large loss, confirming that the cross-store questions require access to
both backends.

\subsection{Repeatability}

The same filtered 330 questions are executed three times with independent
API calls. Table~\ref{tab:repeat} separates aggregate variation from
per-question stability.

\begin{table}[t]
\centering
\caption{Three independent GPT-5-mini runs on the same filtered
330-question subset. Standard deviations are across aggregate run
accuracies.}
\label{tab:repeat}
\small
\setlength{\tabcolsep}{4pt}
\resizebox{\columnwidth}{!}{%
\begin{tabular}{@{}lrrrr@{}}
\toprule
System & Mean $\pm$ SD & All correct & All wrong & Variable \\
\midrule
Agent
& $0.797\pm0.000$ & 224 & 34 & 72 \\
Program one-shot
& $0.697\pm0.009$ & 185 & 56 & 89 \\
\bottomrule
\end{tabular}
}
\end{table}

Although the aggregate agent score is nearly unchanged, 72 questions
(21.8\%) change correctness across runs. For program one-shot, 89
questions (27.0\%) are variable. Stable aggregate accuracy should
therefore not be interpreted as deterministic behavior on individual
questions.

\subsection{Routing and Verifier Diagnostics}

In an auxiliary route-guidance experiment, the ungated agent reaches
0.817 accuracy, direct route guidance reaches 0.800, and route-based tool
trimming reaches 0.814. The gate accepts 31.9\% of questions in the
latter two conditions. Route guidance therefore does not improve answer
accuracy, although tool trimming approximately preserves the ungated
result.

On the 500-question curated route set, the optional verifier activates
on 0.4\% of questions and does not change scalar accuracy. Recorded
execution success is 0.998 with the verifier and 1.000 without it. The
verifier's narrow checks can detect missing tool calls or malformed
outputs, but they do not validate clinical or numeric semantics.

\subsection{In-Sample Capability Audit}

Table~\ref{tab:postfix} reports the 321 scalar questions within the
500-question route set. Errors in the pre-fix system motivated support
for distinct-admission note counts, union, temporal and aggregation
fields, and robust typed-answer extraction.

\begin{table}[t]
\centering
\caption{In-sample capability audit over the 321 scalar questions in the
500-question route set.}
\label{tab:postfix}
\small
\setlength{\tabcolsep}{4pt}
\begin{tabular}{@{}lrr@{}}
\toprule
Route & Pre-fix & Post-fix \\
\midrule
Structured-Only & 1.000 & 1.000 \\
Note-Only & 0.735 & 1.000 \\
Structured$\rightarrow$Note & 1.000 & 1.000 \\
Note$\rightarrow$Structured & 1.000 & 1.000 \\
Parallel-Fusion & 0.512 & 1.000 \\
Temporal-Aggregation & 0.404 & 1.000 \\
\midrule
\textbf{Overall} & 0.735 & \textbf{1.000} \\
\bottomrule
\end{tabular}
\end{table}

The post-fix result confirms that the newly exposed operators address the
observed capability gaps. It is not a held-out generalization result,
because errors on the same route set informed the system changes.

\paragraph{Section summary.}
Hybrid backend access is necessary on cross-store questions, but the
benefit of interactive execution depends on the generation model.
Routing and the optional verifier do not provide measurable answer
accuracy gains. Aggregate results are stable across repeated runs even
though a substantial fraction of individual questions remain
run-sensitive.

\section{Artifact, Release, and Analysis Boundary}
\label{app:boundary}

\subsection{Released Components}

The archive contains benchmark constructors, query and program
generators, backend services, agent runners, baseline adapters,
evaluators, frozen result JSON files, prompts, and the database-free
claim-audit script. The release does not include raw MIMIC-IV notes,
unrestricted patient-level rows, or credentialed source data.

Credentialed users can reconstruct the benchmark against authorized
local installations of MIMIC-IV and MIMIC-IV-Note. Reconstruction
requires the same PostgreSQL tables, Elasticsearch indexes, alias
lexicon, diagnosis resolver, and answer-normalization rules used in the
paper.

\subsection{Reproduction Requirements}

A full rerun additionally requires:

\begin{itemize}\setlength{\itemsep}{1pt}
    \item credentialed MIMIC-IV and MIMIC-IV-Note access;
    \item locally constructed PostgreSQL and Elasticsearch backends;
    \item the filtered benchmark manifests and retained question IDs;
    \item model-provider credentials;
    \item compatible provider model aliases; and
    \item infrastructure and software versions not fully captured in the
    frozen result files.
\end{itemize}

The database-free audit verifies that reported values agree with frozen
per-question outputs. It does not reproduce database construction,
hosted-model behavior, or end-to-end execution.

\subsection{Data-Use Boundary}

MIMIC-IV and MIMIC-IV-Note are restricted-access, deidentified clinical
resources. Raw notes and patient-level source records are not
redistributed. Questions, program templates, route labels, and evaluation
code can be released without note text, while reconstruction of
database-derived answers must remain within an approved credentialed
environment.

\paragraph{Section summary.}
The artifact supports verification of the paper's quantitative claims
and reconstruction by credentialed users. It does not provide a
standalone public copy of the underlying clinical data or guarantee exact
reproduction of hosted-model outputs. Template-held-out evaluation,
assertion-aware note analysis, full clinical adjudication, and
cardinality-sensitive execution analysis require new data or experiments.

\subsection{Public Code Release and Licensing}

Upon publication, all project-owned source code required to construct
the distributable benchmark components, run the query-authoring agent,
train and evaluate the router, execute the baselines, and reproduce the
reported statistical analyses will be released under the permissive MIT
License. The release includes benchmark generators, split construction,
PostgreSQL and Elasticsearch loading utilities, local service
interfaces, prompts, agent and baseline runners, answer normalization,
evaluation scripts, frozen nonrestricted results, and the
database-free paper-claim audit script.

The project license applies only to project-owned software and
distributable metadata. It does not relicense MIMIC-IV,
MIMIC-IV-Note, raw notes, patient-level records, or other
access-controlled material. Those resources remain governed by their
original PhysioNet terms. The repository therefore separates public
code and metadata from restricted inputs, which credentialed users
reconstruct locally. Running
\texttt{scripts/audit\_paper\_claims.py} against the frozen result
manifest checks the headline sample sizes, accuracies, token totals,
paired differences, and statistical-test inputs without requiring
access to the clinical database.

\section{Ethical Statement}

MIMIC-IV resources are deidentified and credentialed; we release no source notes. The benchmark inherits dataset biases, while queries remain fallible. This is not clinical decision support; deployment requires access controls, logging, and prospective validation.

\end{document}